\documentclass[9pt,conference]{IEEEtran}
\IEEEoverridecommandlockouts

\usepackage{cite}
\usepackage{amsmath,amssymb,amsfonts}
\usepackage{graphicx}
\usepackage{booktabs}
\usepackage{tabularx}
\usepackage{array}
\usepackage{xcolor}
\usepackage[ruled,vlined,linesnumbered]{algorithm2e}
\usepackage[hidelinks]{hyperref}

\newcommand{\id}[1]{\text{\normalfont\footnotesize\sffamily #1}}
\newcommand{\tid}[1]{\text{\normalfont\scriptsize\sffamily #1}}

\begin{document}

\title{Prism: Agent-Collaborative Hybrid Cost Model Design for AI Accelerators}

\author{Boyu Li, Qianyue Cao, Yulong Zu, Jiawei Geng, Zongwei Zhu and Xi Li
}

\IEEEaftertitletext{\vspace{-1.35\baselineskip}}
\maketitle

\begin{abstract}
Design space exploration (DSE) for AI accelerators requires cost models that are both accurate and fast to query. White-box methods build analytical formulas from hardware mechanisms and extrapolate reliably across scales, yet often miss complex contention or load imbalance. Black-box methods train machine learning models from simulation samples to capture complex behaviors, yet depend heavily on input feature choice and sample coverage. Hybrid modeling combines both strengths, but existing work typically fixes one formula, feature set, and regression model by hand for a single target architecture, which often breaks down when hardware bottlenecks change. We present \textbf{Prism}, an agent-collaborative framework that automates hybrid cost model design. Prism organizes basic analytical formulas, multi-level feature sets, and white-box, hybrid, and black-box predictors into a unified \textbf{feature-model graph}. Numerical tools first rule out overly simplified features that erase real latency differences and select the fastest model that meets target accuracy. Only when prediction error remains high for unresolved reasons does Prism invoke large language model (LLM) agents on demand to analyze the bottleneck and guide the next batch of simulations. Across six tasks spanning dense arrays, on-chip interconnects, and sparse accelerators, Prism achieves $0.86\%$ to $7.14\%$ mean absolute percentage error with $220\times$ to $6{,}683\times$ query speedups over cycle-accurate simulation, reducing overall mean error by $51.2\%$ over pure black-box models and $45.1\%$ over predefined fixed hybrids while cutting LLM calls by $66.7\%$ and token usage by $67.7\%$ compared with fixed dual-agent polling.
\end{abstract}


\section{Introduction}
\label{sec:intro}

Design space exploration (DSE) searches large parameter spaces across compute arrays, memory buffers, and interconnects to find AI accelerator designs that meet performance and resource goals~\cite{tpuv4,a100,gamma,cosa,sakhuja_hpca23,agenticdse}. Because candidate designs number in the tens of thousands, evaluating every point via cycle-accurate simulation~\cite{scalesim_ispass20,scalesim3,booksim,stonne} is prohibitively slow. DSE therefore relies on fast cost models that remain accurate enough to rank competing designs while keeping single-query runtime low.

Existing cost models generally take either a white-box or a black-box form. White-box methods express computation and data transfer via analytical formulas: Timeloop estimates latency and energy from workload, architecture, and mapping specifications~\cite{timeloop,accelergy,sparseloop}, and MAESTRO evaluates execution cycles through dataflow and reuse analysis~\cite{maestro,tenet,chiplet_actuary}. When hardware execution is regular, such formulas run fast and extrapolate across scales. When port stalls, network queuing, or scheduling effects become significant, however, simplified formulas miss major latency costs, whereas adding fine-grained state tracking increases both manual effort and query time.

\begin{figure}[t!]
    \centering
    \includegraphics[width=\columnwidth]{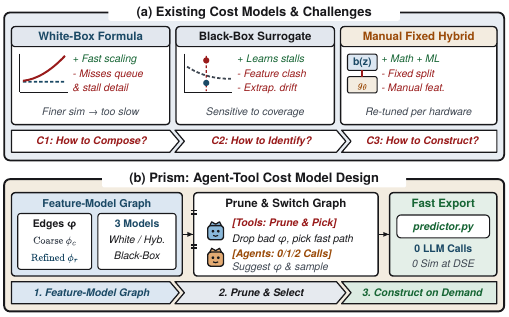}
    \caption{(a) Limitations of existing cost modeling approaches and three progressive challenges in automating hybrid design, and (b) our proposed \textbf{Prism} agent-collaborative cost model design framework.}
    \label{fig:motivation}
\end{figure}

Black-box methods train machine learning models directly from simulated configuration and latency pairs~\cite{kaufman_tpu,neusight,boom_explorer}, avoiding manual derivation of low-level execution details. For instance, PerfSAGE uses graph neural networks to predict latency, energy, and memory footprint on edge hardware from computation graphs~\cite{perfsage}. Data-driven models fit complex nonlinear trends that are hard to write in closed form, yet their accuracy hinges on whether input features retain the factors governing hardware speed and whether limited simulation samples adequately cover the design space~\cite{gao_bo_iccad24,esm,qbc,tdesign}.

Because analytical formulas and machine learning have complementary strengths, recent studies propose hybrid cost models combining both. DOSA trains a neural network to predict residual corrections on top of analytical latency estimates~\cite{dosa}, and Concorde feeds analytical processor resource loads into machine learning regressors~\cite{concorde,llmulator}. Although these works show the value of combining formulas with learning, which formula to retain, which features to pass into the learner, and which regressor to fit are manually fixed for one architecture. Moving to another hardware module or workload where the main bottleneck shifts often breaks that fixed pairing, forcing architects to redesign the model structure by hand.

Automating hybrid cost model design across diverse accelerator modules requires solving three progressive questions (Fig.~\ref{fig:motivation}(a)):
\begin{itemize}
    \item \textbf{How to represent and combine (C1):} different hardware regimes favor a pure formula, a formula plus learned correction, or a pure black-box model at varying feature detail. A unified structure must span these choices and export chosen models as fast code.
    \item \textbf{How to detect missing detail and select models (C2):} given candidate features at different detail levels and multiple model forms, the system must check from small sample sets whether simplified features erase real performance differences, and trade off accuracy against query speed.
    \item \textbf{How to sample and build iteratively (C3):} when prediction error remains high, the system must coordinate bottleneck analysis, targeted simulation sampling, and model updates within a tight budget so new samples steadily improve model quality.
\end{itemize}

In manual modeling, architects rely on hardware experience to make these judgments: comparing configuration parameters with high-error cases to tell whether a model fails because a formula ignores contention, simplified features hide load imbalance, or samples miss a sharp transition region, and then picking informative configurations to simulate next. Large language models (LLMs)~\cite{agenticdse,lemoe,gpt4aigchip,chatcpu,llmsr} are well suited to automate this qualitative domain reasoning, whereas exact tasks such as testing whether simplified features lose information, fitting regressors, running cross-validation, and timing queries are handled reliably by deterministic numerical programs. Combining numerical programs with on-demand LLM agents invoked only when accuracy falls short for unresolved reasons~\cite{autogen,xu_limits} brings hardware reasoning into automated modeling while avoiding unnecessary LLM overhead.

Following this insight, we propose \textbf{Prism} (Fig.~\ref{fig:motivation}(b)), an agent-collaborative hybrid cost model design framework:
\begin{enumerate}
    \item \textbf{Modular Representation via a Feature-Model Graph.} We propose a \textbf{feature-model graph} with analytical calculations and white-box, hybrid, and black-box predictors as nodes connected by directed edges carrying multi-level features, where every path exports directly into a standalone predictor.
    \item \textbf{Accuracy- and Speed-Aware Path Identification.} From sample pairs with identical simplified features, we derive a minimum relative error bound to eliminate overly coarse feature edges before fitting, and select the fastest path once target accuracy is met.
    \item \textbf{On-Demand Agent-Guided Batched Construction.} LLM agents are woken only on unresolved errors to analyze bottlenecks and pick sampling strategies while numerical tools update the selected path, achieving $0.86\%$ to $7.14\%$ MAPE and $220\times$ to $6{,}683\times$ speedups across six tasks while cutting LLM calls by $66.7\%$.
\end{enumerate}
Our source code is available at \url{https://anonymous.4open.science/r/Prism-DC58/}.

\section{Modeling Task and Basic Principles}
\label{sec:problem}

\textbf{Offline Construction and Online Querying.} In hardware DSE, the parameter space $\mathcal{X}$ (array dimensions, buffer sizes, bandwidths, or injection rates) is specified by the exploration task, and the goal is to build a fast predictor $\hat{y}(x)$ for a target latency metric. Offline construction evaluates at most $B$ configurations on a slow reference evaluator $\mathcal{O}(x)$ (cycle-accurate simulation, RTL simulation, or hardware profiling) and uses a cross-validation threshold $\boldsymbol{\epsilon} = (\epsilon_{\mathrm{avg}}, \epsilon_{\mathrm{tail}})$ as its accuracy reference: once candidate models reach $\boldsymbol{\epsilon}$, the system picks the model with the lowest single-query runtime and skips further LLM calls, whereas if $\boldsymbol{\epsilon}$ is not reached within budget $B$, it continues targeted sampling and outputs the lowest-error model at budget completion. Once built, the chosen model exports as a standalone script (\id{predictor.py}) for fast online DSE queries~\cite{sakhuja_hpca23,agenticdse,timeloop}.

\begin{figure*}[t]
    \centering
    \includegraphics[width=\textwidth]{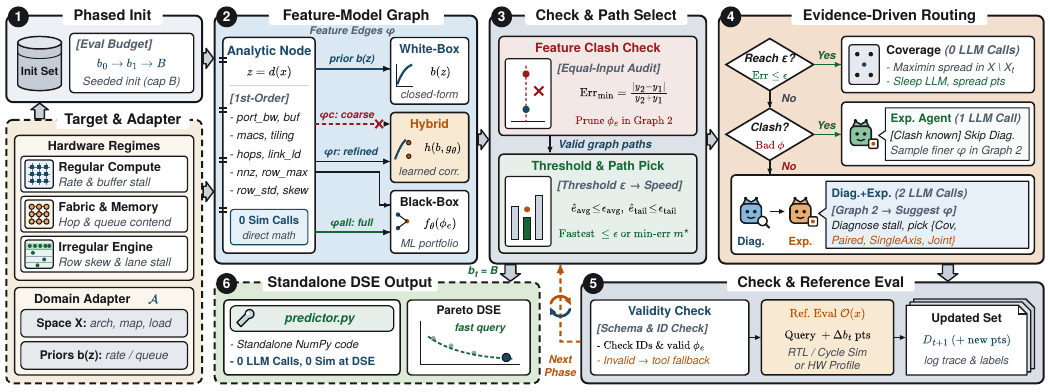}
    \caption{Six-step closed-loop workflow in Prism: (1) initial sampling under budget cap $B$, (2) feature-model graph connecting an analytical node, multi-level feature edges, and three predictor nodes, (3) ruling out clashing feature edges and selecting paths with reference threshold $\boldsymbol{\epsilon}$, (4) routing across $0$, $1$, or $2$ LLM calls, (5) validity checking and batched reference evaluation $\mathcal{O}(x)$, and (6) standalone predictor export.}
    \label{fig:overview}
\end{figure*}

\textbf{Information Loss in Simplified Features.} With only a few dozen simulation samples, feeding all raw parameters into a regressor risks overfitting. Summarizing parameters into a compact feature vector $\phi(x)$ (such as merged port volume or total nonzero count) eases small-sample fitting, yet excessive simplification can map distinct hardware states with very different latencies to identical feature values, which we refer to as a \emph{feature clash} (Fig.~\ref{fig:motivation}(a)).

If two simulated configurations $x_1$ and $x_2$ take identical values under a simplified feature set, $\phi(x_1) = \phi(x_2)$, while their true latencies satisfy $0 < y_1 < y_2$, any deterministic model taking only $\phi(x)$ outputs the same value $p$ on both points. Equating the two relative errors $(p - y_1)/y_1 = (y_2 - p)/y_2$ (at $p^\star = \frac{2y_1 y_2}{y_1 + y_2}$) gives the minimum worst-case relative error on $\{x_1, x_2\}$:
\begin{equation}
\label{eq:collision_floor}
\mathrm{Err}_{\min} = \frac{y_2 - y_1}{y_2 + y_1}.
\end{equation}
For example, on a sparse accelerator, two $8$-nonzero tiles take $2{,}568$ cycles when spread evenly across rows, but $4{,}268$ cycles when concentrated in row zero. Recording only ``total nonzeros $= 8$'' forces at least $24.9\%$ error by Eq.~\eqref{eq:collision_floor} regardless of regressor complexity, well above a $5\%$ target. Whenever observed samples show $\mathrm{Err}_{\min} > \epsilon_{\mathrm{avg}}$ for a simplified feature set, it can be ruled out before fitting any model and without calling an LLM agent to guess the cause. When no clash occurs yet error exceeds $\boldsymbol{\epsilon}$, LLM agents analyze the bottleneck and guide new simulations (Fig.~\ref{fig:motivation}(b)).

\section{The Prism Framework}
\label{sec:framework}

Prism implements this closed loop in six steps around a \textbf{feature-model graph} (Fig.~\ref{fig:overview}), iterating between path selection (Step 3), on-demand agent routing (Step 4), and parallel batch simulation (Step 5) before standalone code export (Step 6).

\subsection{Representation: Nodes and Edges of the Feature-Model Graph}
\label{subsec:decomposition}

To avoid locking diverse hardware modules into one fixed hybrid template, Prism represents candidate modeling choices as a directed \textbf{feature-model graph} (Fig.~\ref{fig:overview}, Step 2). Basic relationships from a module's specification (such as work divided by compute units, transfer volume divided by bandwidth, link traffic under deterministic routing, or existing first-order estimators~\cite{timeloop,maestro}) are written once in a concise interface $\mathcal{A}$, reused across scales and workloads, and connected across three parts:

\begin{figure*}[t]
    \centering
    \includegraphics[width=\textwidth]{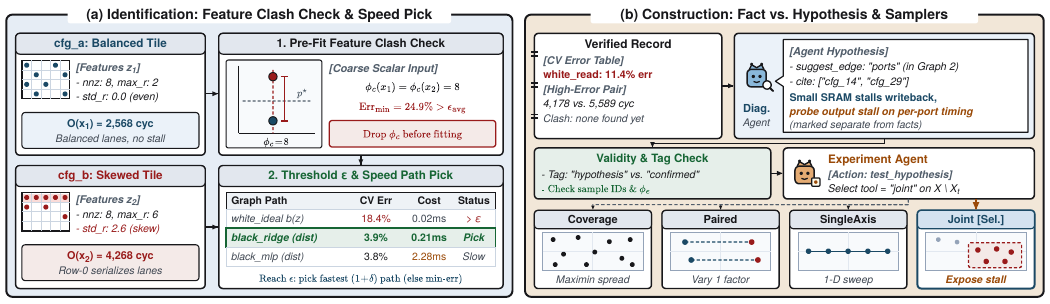}
    \caption{Worked walkthrough of identification and construction in Prism: (a) pre-fit feature clash check rules out coarse scalar edge $\phi_c$ ($24.9\%$ minimum error bound), after which threshold $\boldsymbol{\epsilon}$ selects fast \id{black\_ridge} on refined features, and (b) $\text{Agent}_{\mathrm{Diag}}$ proposes a bottleneck and feature-edge hypothesis (\id{ports}) kept separate from confirmed facts before $\text{Agent}_{\mathrm{Exp}}$ chooses among four deterministic sampling strategies.}
    \label{fig:mechanism}
\end{figure*}

\textbf{1) Left Analytical Node.} From configuration $x$, the analytical node computes basic hardware quantities $z = d(x)$ and a first-order latency formula $b(z)$, such as ideal port transfer cycles, routing link loads, or uniform-throughput cycles.

\textbf{2) Directed Multi-Granularity Feature Edges.} Directed edges from the analytical node to learned nodes control how much detail is passed to regressors. Because too many raw features overfit small samples while overly compressed features risk erasing bottlenecks, the graph offers three levels: a \emph{coarse edge} ($\phi_c$) passes module totals such as merged read time or total nonzeros, a \emph{refined edge} ($\phi_r$) retains structural statistics such as per-port wait times, link load distributions, or per-row counts, and a \emph{full edge} ($\phi_{\mathrm{all}}$) passes all configuration parameters and analytical quantities, alongside a direct prior edge carrying $b(z)$ to the white-box node.

\textbf{3) Right Predictor Nodes.} Depending on how closely $b(z)$ matches actual hardware behavior, three predictor nodes define the candidate forms:
\begin{equation}
\label{eq:model_forms}
\hat{y}_{\mathrm{white}} = b(z),\;
\hat{y}_{\mathrm{hybrid}} = h(b(z), g_\theta(\phi_e(z))),\;
\hat{y}_{\mathrm{black}} = f_\theta(\phi_e(z)).
\end{equation}
The \emph{white-box node} outputs $b(z)$ directly when execution is regular at minimal query cost. The \emph{hybrid node} retains $b(z)$ for cross-scale scaling while training $g_\theta(\phi_e(z))$ to correct contention or queuing deviations: when $b(z)$ computes a positive cycle baseline (systolic arrays and sparse engines), it fits $\log(y / b(z)) \approx g_\theta(\phi_e(z))$ and predicts $b(z)\exp(g_\theta(\phi_e(z)))$ (zeroing the stall term when output SRAM holds all outputs without stalling), whereas when analytical preprocessing yields link-load and queuing terms (interconnects), it fits packet latency directly over those load factors. The \emph{black-box node} bypasses $b(z)$ when idealized assumptions conflict with real behavior (such as severe sparse skew), predicting via $f_\theta(\phi_e(z))$ so a mismatched formula does not distort learning. Across rounds, Step 4 agents suggest which edge to test on unresolved errors while Step 3 eliminates clashing edges and updates the active path.

\subsection{Identification: Ruling Out Clashing Edges and Speed Selection}
\label{subsec:identification}

Given observed samples $D_t$ at round $t$, Step 3 screens candidate paths in two steps (Fig.~\ref{fig:overview}, Step 3 and Fig.~\ref{fig:mechanism}(a)):

\textbf{Step 1: Eliminating Clashing Feature Edges Before Fitting.} Before training any regressor, Prism scans $D_t$ for sample pairs sharing identical values on edge $\phi_e$ via Eq.~\eqref{eq:collision_floor}. Whenever $\mathrm{Err}_{\min} > \epsilon_{\mathrm{avg}}$, edge $\phi_e$ has erased real latency differences and is removed immediately, avoiding wasted fitting on models using only $\phi_e$. In Fig.~\ref{fig:mechanism}(a), balanced tile \id{cfg\_a} ($2{,}568$ cycles) and skewed tile \id{cfg\_b} ($4{,}268$ cycles) clash on $\phi_c = 8$ ($\mathrm{Err}_{\min} = 24.9\% > 5\%$), eliminating $\phi_c$ while retaining refined edge \id{dist}. With only $8$ or $16$ observations in early rounds, $K$-fold CV alone can vary with fold splits (for instance, if two clashing points land in the same training fold), whereas Eq.~\eqref{eq:collision_floor} deterministically flags missing feature detail from a single clashing pair before fitting and directly tells Step 4 to skip redundant diagnosis.

\begin{table}[t!]
\centering
\caption{Six Hardware Cost Modeling Tasks, Reference Simulators, and Unseen Test Splits (Total Simulation Budget $B = 32$ per Task)}
\label{tab:tasks}
\scriptsize
\renewcommand{\arraystretch}{1.08}
\setlength{\tabcolsep}{3.2pt}
\begin{tabularx}{\columnwidth}{@{}ll>{\raggedright\arraybackslash}X@{}}
\toprule
\textbf{Task} & \textbf{Simulator} & \textbf{Hardware Setup \& Unseen Test Split ($24$ pts/task)} \\
\midrule
\id{Dense-S} & SCALE-Sim v3 & $8{\times}8$ systolic GEMM $(48,32,64)$, output SRAM $0.0625$--$16\text{ KiB}$. Train read BW $\{2\text{--}64\}$, test $\{13,26,52,104,208\}$ ($3.25\times$ extrap.). \\
\id{Dense-L} & SCALE-Sim v3 & $16{\times}16$ systolic GEMM $(64,64,128)$, write BW $\{1\text{--}8\}$ and small output SRAM causing writeback stalls, $3.25\times$ read BW extrap. \\
\midrule
\id{NoC-S} & BookSim 2.0 & $2{\times}2$ XY mesh ($2$ VCs, $4$-flit buffers), uniform/transpose traffic, train injection rate $0.02$--$0.22$, $24$ unseen test injection rates. \\
\id{NoC-L} & BookSim 2.0 & $4{\times}4$ XY mesh ($2$ VCs, $4$-flit buffers), multihop queuing contention across traffic patterns and $24$ unseen injection rates. \\
\midrule
\id{Sparse-S} & STONNE & Sparse GEMM $(24,24,48)$, train NNZ $\{3M,6M,9M\}$, test $\{3M\text{--}11M\}$, varying $4$ row skews, multipliers $\{16,32,64\}$, BW $\{4,8,16\}$, $3$ tilings. \\
\id{Sparse-L} & STONNE & Larger sparse GEMM $(32,32,64)$, same hardware ranges across tile shapes $\{(4,4),(8,2),(4,8)\}$ and $4$ uneven row distributions ($24$ pts). \\
\bottomrule
\end{tabularx}
\end{table}

\textbf{Step 2: Accuracy-First, Speed-Aware Path Selection.} On remaining paths, Prism runs $K$-fold CV on $D_t$ to obtain $(\hat{e}_{\mathrm{avg}}, \hat{e}_{\mathrm{tail}})$ and measures single-query runtime $\hat{c}$ (including analytical quantities). Because DSE queries the model tens of thousands of times, once multiple paths meet target accuracy ($\hat{e}_{\mathrm{avg}} \le \epsilon_{\mathrm{avg}}$ and $\hat{e}_{\mathrm{tail}} \le \epsilon_{\mathrm{tail}}$), picking a slow neural network wastes DSE time for minimal gain. Prism finds the fastest qualifying runtime $c_{\min}$ and chooses the lowest-error path $m^\star$ within $(1 + \delta)c_{\min}$. In Fig.~\ref{fig:mechanism}(a), \id{white\_ideal} misses $\boldsymbol{\epsilon}$ at $18.4\%$, while both \id{black\_ridge} ($0.21\text{ ms}$) and \id{black\_mlp} ($2.28\text{ ms}$) meet $\boldsymbol{\epsilon}$, so Prism picks $10\times$ faster \id{black\_ridge}. If no path reaches $\boldsymbol{\epsilon}$ yet, Prism retains the lowest-error path as $m^\star$ and enters targeted sampling.

\begin{algorithm}[t]
\caption{Feature-Model Graph Construction in Prism}
\label{alg:prism}
\DontPrintSemicolon
\footnotesize
\KwIn{Space $\mathcal{X}$, evaluator $\mathcal{O}(x)$, interface $\mathcal{A}$, budget $B$ (batches $b_0 < \dots < b_T = B$), threshold $\boldsymbol{\epsilon}$, speed slack $\delta$}
\KwOut{Standalone predictor \id{predictor.py}, build log}
Initialize feature-model graph via $\mathcal{A}$ and evaluate batch $b_0$ via $\mathcal{O}(x)$ to form $D_0$\;
\For{$t = 0$ \KwTo $T$}{
    Eliminate feature edges with $\mathrm{Err}_{\min} > \epsilon_{\mathrm{avg}}$ via Eq.~\eqref{eq:collision_floor}\;
    Run $K$-fold CV $(\hat{e}_{\mathrm{avg}}, \hat{e}_{\mathrm{tail}})$ and time query cost $\hat{c}$ on remaining paths\;
    \lIf{any path reaches $\boldsymbol{\epsilon}$}{select lowest-error $m^\star$ within $(1+\delta)c_{\min}$}
    \lElse{retain lowest-error path as $m^\star$}
    \lIf{$t = T$}{\textbf{break}}
    \uIf{$m^\star$ reached $\boldsymbol{\epsilon}$}{
        $\text{sampler} \leftarrow \id{Coverage}$ \tcp*[r]{0-Call: 0 LLM calls}
    }
    \uElseIf{a clashing edge was eliminated}{
        $\text{sampler} \leftarrow \text{CheckValid}(\text{Agent}_{\mathrm{Exp}}(\text{record}))$ \tcp*[r]{1-Call: 1 LLM call}
    }
    \Else{
        $\text{hyp} \leftarrow \text{CheckValid}(\text{Agent}_{\mathrm{Diag}}(\text{record}))$ \tcp*[r]{2-Call: 2 LLM calls}
        $\text{sampler} \leftarrow \text{CheckValid}(\text{Agent}_{\mathrm{Exp}}(\text{record}, \text{hyp}))$\;
    }
    Evaluate next batch $\Delta b_t$ in parallel via $\text{sampler}$ and $\mathcal{O}(x)$ to update $D_{t+1}$\;
}
Refit final path $m^\star$ on $D_T$ and export standalone \id{predictor.py}\;
\end{algorithm}

\subsection{Construction: Batched Sampling and On-Demand LLM Calls}
\label{subsec:construction}

Under fixed budget $B$, simulating all points upfront wastes budget on smooth regions while missing contention or skew corners, whereas single-point updates prevent parallel simulation and add retraining and LLM overhead. Prism acquires samples in two or three batches ($b_0 < b_1 < \dots < b_T = B$), simulating each batch in parallel and routing across three paths (Fig.~\ref{fig:overview}, Step 4 and Algorithm~\ref{alg:prism}):
\textbf{(1) \id{0-Call} (0 LLM calls):} once $m^\star$ meets $\boldsymbol{\epsilon}$, deterministic \id{Coverage} spreads points evenly across unexplored regions.
\textbf{(2) \id{1-Call} (1 LLM call):} when $m^\star$ exceeds $\boldsymbol{\epsilon}$ yet Step 3 already eliminated a clashing coarse edge via Eq.~\eqref{eq:collision_floor}, missing feature detail is confirmed, so Prism skips diagnosis and makes $1$ LLM call to $\text{Agent}_{\mathrm{Exp}}$ to sample over finer features.
\textbf{(3) \id{2-Call} (2 LLM calls):} when $m^\star$ exceeds $\boldsymbol{\epsilon}$ without a clash, Prism first calls $\text{Agent}_{\mathrm{Diag}}$ to inspect CV errors and high-error pairs, explain the likely bottleneck, and suggest a feature edge to test (such as \id{ports} in Fig.~\ref{fig:mechanism}(b)). Because an LLM explanation is an empirical judgment rather than a proven fact, Prism tags it as an unverified \id{hypothesis} separate from numerically \id{confirmed} clashes, verifies that cited sample IDs exist in $D_t$ and the suggested edge remains active, and passes it to $\text{Agent}_{\mathrm{Exp}}$.

\textbf{Four Deterministic Sampling Strategies.} The experiment agent ($\text{Agent}_{\mathrm{Exp}}$) chooses among four strategies reading only public configuration parameters: \textbf{\id{Coverage}} picks unexplored points farthest from existing samples to cover the space evenly, \textbf{\id{Paired}} holds workload and hardware resources fixed while varying one factor (traffic pattern or row skew) to isolate its latency impact, \textbf{\id{SingleAxis}} sweeps one key knob across scales, and \textbf{\id{Joint}} pairs wide external settings (high read bandwidth) with tight local settings (small output SRAM) so stalls normally hidden behind slow reads stand out clearly.

\textbf{Validation and Standalone Export (Steps 5--6).} Before running any agent proposal, Step 5 checks JSON schema validity, confirms cited sample IDs exist in $D_t$, and verifies any suggested edge was not eliminated by Eq.~\eqref{eq:collision_floor}, falling back to \id{Coverage} otherwise. At budget $B$, Step 6 refits $m^\star$ on $D_T$ and serializes the analytical formulas, scaling constants, and learned weights (linear coefficients, kernel weights, or packed tree arrays) into a pure-NumPy module (\id{predictor.py}) with zero ML framework, simulator, or LLM dependencies at DSE.

\section{Experimental Evaluation}
\label{sec:eval}

We evaluate Prism around three questions: \textbf{RQ1} How accurate and fast are Prism's cost models across distinct hardware modules and unseen test points? \textbf{RQ2} Why do different hardware scenarios match different feature edges and model nodes, and how much error does automatic matching save over pure black-box or fixed hybrid structures? \textbf{RQ3} How many LLM calls and tokens does on-demand routing save across different random initial sample sets?

\subsection{Hardware Tasks and Evaluation Setup}
\label{subsec:setup}

To cover three distinct latency mechanisms (regular compute with port stalls, nonlinear queuing, and input-dependent load imbalance), we build six tasks paired across smaller (\id{-S}) and larger (\id{-L}) scales on three simulators (Table~\ref{tab:tasks}), all running the same Prism codebase:
\textbf{(1) Dense systolic arrays (\id{Dense-S}, \id{Dense-L})} use \textbf{SCALE-Sim v3}~\cite{scalesim3} on output-stationary arrays, predicting total cycles to finish GEMM and write outputs into on-chip SRAM, including compute cycles and stalls from limited bandwidth or full output buffers (excluding background off-chip DRAM drain after completion). Test sets span unseen interior read bandwidths $\{13,26,52\}$ and $3.25\times$ extrapolated bandwidths $\{104,208\}$.
\textbf{(2) On-chip interconnects (\id{NoC-S}, \id{NoC-L})} use \textbf{BookSim 2.0}~\cite{booksim} on XY meshes to predict average packet latency across uniform and transpose traffic at $24$ unseen injection rates.
\textbf{(3) Sparse accelerators (\id{Sparse-S}, \id{Sparse-L})} use \textbf{STONNE}~\cite{stonne} to predict kernel cycles while varying nonzero counts, four row-skew patterns, multipliers, bandwidths, and tile shapes simultaneously.

Every build uses budget $B = 32$ ($8 \to 16 \to 32$ batches), $3$-fold CV threshold $\epsilon_{\mathrm{avg}} = 5\%$, $\epsilon_{\mathrm{tail}} = 10\%$, speed slack $\delta = 10\%$, and \id{deepseek-flash}. Learned nodes share nine regressors (fitted on log-latency or log-ratio targets): Ridge (\id{ridge\_0.1}, \id{ridge\_1.0}), RBF Kernel Ridge (\id{kernel}), ExtraTrees (\id{trees}, $48$ trees), Huber GBDT (\id{boost\_2}, \id{boost\_3}), Gaussian Processes (\id{gp\_matern}, \id{gp\_rbf}), and $3$-layer MLPs (\id{mlp\_64x3}). All methods are scored on $144$ unseen test points ($24$ per task) with predictions fixed before test simulation, and speedups report median per-point ratios of simulator to standalone runtime ($50$ warmup plus $400$ timed queries).

\begin{figure*}[t]
\centering
\makeatletter\def\@captype{table}\makeatother
\caption{Test Accuracy (MAPE and P90), Query Latency, Speedup over Simulation, and Selected Feature-Model Graph Paths across Six Tasks ($144$ Unseen Test Points, Shared $B=32$ Pool for Same-Data Baselines and $3$-Run Mean for External Baselines)}
\label{tab:main_results}
\scriptsize
\renewcommand{\arraystretch}{1.02}
\setlength{\tabcolsep}{0pt}
\begin{tabular*}{\textwidth}{@{\extracolsep{\fill}}llccccccccc@{}}
\toprule
\textbf{Hardware} & \textbf{Method} & \textbf{Small MAPE / P90} & \textbf{Large MAPE / P90} & \textbf{Mean MAPE} & \textbf{Mean P90} & \textbf{Pts} & \textbf{Lat.\ ($\mu$s)} & \textbf{Speedup} & \textbf{vs.\ Blk} & \textbf{Selected Path (Edge $\to$ Node)} \\
\midrule
\textbf{Dense} & Direct Black-Box & $4.00\% \; / \; 7.65\%$ & $21.27\% \; / \; 47.87\%$ & $12.64\%$ & $27.76\%$ & $32.0$ & $292.4$ & $2{,}325\times$ & $1.00\times$ & $\phi_{\mathrm{all}} \to$ Black-box node \\
(\tid{Dense-S}, & Predefined Hybrid & $2.40\% \; / \; 7.43\%$ & $2.80\% \; / \; 7.29\%$ & $2.60\%$ & $7.36\%$ & $32.0$ & $392.5$ & $2{,}620\times$ & $1.18\times$ & Fixed read formula $\times$ ML \\
\tid{Dense-L}) & DOSA Direct$^\dagger$~\cite{dosa} & $5.68\% \; / \; 10.82\%$ & $17.51\% \; / \; 35.14\%$ & $11.59\%$ & $22.98\%$ & $32.0$ & $4{,}060.9$ & $167\times$ & $0.07\times$ & $7$-layer GELU MLP \\
 & DOSA Residual$^\dagger$~\cite{dosa} & $1.35\% \; / \; 0.96\%$ & $2.94\% \; / \; 8.96\%$ & $2.14\%$ & $4.96\%$ & $32.0$ & $2{,}277.2$ & $1{,}019\times$ & $0.45\times$ & Read formula $+$ $7$-layer MLP \\
 & ESM~\cite{esm} & $8.15\% \; / \; 15.93\%$ & $16.23\% \; / \; 28.99\%$ & $12.19\%$ & $22.46\%$ & $32.0$ & $160.7$ & $4{,}020\times$ & $1.80\times$ & Stratified active sampling \\
 & \textbf{Prism (Ours)} & $\mathbf{1.35\% \; / \; 0.96\%}$ & $\mathbf{2.80\% \; / \; 7.29\%}$ & $\mathbf{2.08\%}$ & $\mathbf{4.13\%}$ & $\mathbf{32.0}$ & $351.3$ & $\mathbf{6{,}683\times}$ & $\mathbf{2.96\times}$ & \textbf{S: Prior$\to$White / L: \tid{ports}$\to$Hyb.\ Trees} \\
\midrule
\textbf{NoC} & Direct Black-Box & $0.58\% \; / \; 1.04\%$ & $1.13\% \; / \; 2.60\%$ & $0.85\%$ & $1.82\%$ & $32.0$ & $200.2$ & $657\times$ & $1.00\times$ & $\phi_{\mathrm{all}} \to$ Black-box node \\
(\tid{NoC-S}, & Predefined Hybrid & $0.60\% \; / \; 1.07\%$ & $1.13\% \; / \; 2.60\%$ & $0.86\%$ & $1.83\%$ & $32.0$ & $209.1$ & $661\times$ & $0.98\times$ & Fixed \tid{route} $\to$ Hybrid node \\
\tid{NoC-L}) & ESM~\cite{esm} & $2.20\% \; / \; 2.87\%$ & $1.25\% \; / \; 2.39\%$ & $1.73\%$ & $2.63\%$ & $21.3$ & $251.1$ & $547\times$ & $0.82\times$ & Stratified active (early stop) \\
 & \textbf{Prism (Ours)} & $\mathbf{0.60\% \; / \; 1.07\%}$ & $\mathbf{1.13\% \; / \; 2.60\%}$ & $\mathbf{0.86\%}$ & $\mathbf{1.83\%}$ & $\mathbf{32.0}$ & $209.1$ & $\mathbf{661\times}$ & $0.98\times$ & \textbf{\tid{route} edge $\to$ Hybrid Ridge} \\
\midrule
\textbf{Sparse} & Direct Black-Box & $7.11\% \; / \; 15.83\%$ & $7.17\% \; / \; 18.79\%$ & $7.14\%$ & $17.31\%$ & $32.0$ & $211.9$ & $220\times$ & $1.00\times$ & $\phi_{\mathrm{dist}} \to$ Black-box node \\
(\tid{Sparse-S}, & Predefined Hybrid & $13.52\% \; / \; 34.79\%$ & $16.29\% \; / \; 38.75\%$ & $14.91\%$ & $36.77\%$ & $32.0$ & $207.3$ & $215\times$ & $0.99\times$ & Fixed ideal formula $\times$ ML \\
\tid{Sparse-L}) & ESM~\cite{esm} & $14.07\% \; / \; 32.16\%$ & $7.18\% \; / \; 17.51\%$ & $10.62\%$ & $24.84\%$ & $32.0$ & $245.5$ & $182\times$ & $0.83\times$ & Stratified active sampling \\
 & \textbf{Prism (Ours)} & $\mathbf{7.11\% \; / \; 15.83\%}$ & $\mathbf{7.17\% \; / \; 18.79\%}$ & $\mathbf{7.14\%}$ & $\mathbf{17.31\%}$ & $\mathbf{32.0}$ & $211.9$ & $\mathbf{220\times}$ & $\mathbf{1.00\times}$ & \textbf{\tid{dist} edge $\to$ Black-box Ridge} \\
\bottomrule
\multicolumn{11}{@{}l@{}}{\scriptsize $^\dagger$DOSA~\cite{dosa} builds on an analytical model specific to dense tensor arrays and buffers, so it is evaluated on the Dense tasks.} \\
\end{tabular*}
\par\vspace{5.5pt}
\makeatletter\def\@captype{figure}\makeatother
\includegraphics[width=0.985\textwidth]{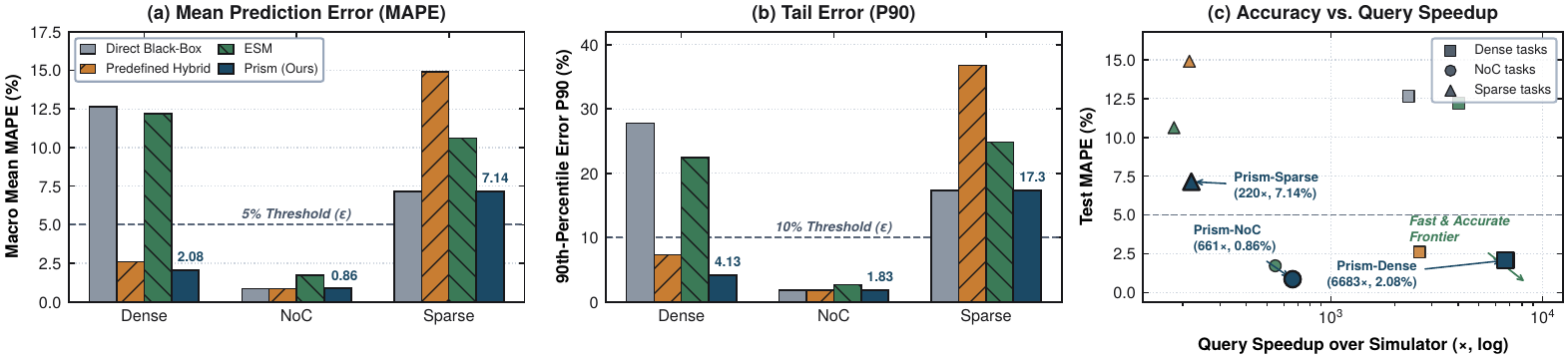}
\caption{Accuracy and query speedup across all three hardware categories for the four cross-domain methods ($144$ unseen test points, $B=32$): (a) mean MAPE with the $5\%$ reference threshold $\epsilon_{\mathrm{avg}}$, (b) $90$th-percentile error (P90) with the $10\%$ threshold $\epsilon_{\mathrm{tail}}$, and (c) query speedup over simulation vs.\ test MAPE.}
\label{fig:end_to_end}
\end{figure*}

\subsection{Compared Baselines}
\label{subsec:baselines}

To isolate feature-model matching, compare against representative cost modeling frameworks, and measure LLM agent efficiency, we evaluate three groups of baselines:

\textbf{1) Model-Structure Baselines (for RQ2, trained on the same $32$ samples as Prism).} \textbf{Direct Black-Box} selects among the nine regressors on full or distribution features without analytical formulas to test pure ML under extrapolation. \textbf{Predefined Hybrid} fixes one hybrid form by hand, enforcing ``first-order formula $\times$ learned correction'' on Dense and Sparse and a preset route hybrid on NoC to test what happens when a fixed formula diverges from actual hardware behavior.

\textbf{2) Representative Prior Frameworks (for RQ1).} \textbf{ESM}~\cite{esm} is an active-learning black-box surrogate method that partitions the design space into low, medium, and high load intervals, acquires batches ($8 \to 16 \to 32$) with double sample quota on intervals whose CV error still exceeds $5\%$ to train an MLP, and stops early once all three intervals reach $5\%$ CV error ($3$-run mean) across all three hardware categories. \textbf{DOSA}~\cite{dosa} (\textbf{DOSA Direct} and \textbf{DOSA Residual}) is a differentiable cost model for dense accelerators, where DOSA Direct predicts latency directly with a $7$-layer GELU MLP and DOSA Residual trains the $7$-layer MLP to predict residual corrections on top of analytical compute and memory estimates (shared $32$ samples, $3$-run mean). Because DOSA's analytical base is built specifically for dense MAC arrays and buffers, it is evaluated on the Dense tasks in Table~\ref{tab:main_results}, while Fig.~\ref{fig:end_to_end} plots the four cross-domain methods.

\textbf{3) Agent-Routing Baselines (for RQ3, running independent $8 \to 16 \to 32$ builds).} \textbf{Fixed Dual-Role} calls both diagnosis and experiment agents every round ($2$ LLM calls/round) regardless of error. \textbf{Single-Agent} merges bottleneck analysis and sampling selection into one prompt ($1$ LLM call/round). \textbf{Concise State} removes the explicit distinction between numerically confirmed clashes and LLM hypotheses in the handoff message, and \textbf{Adaptive Rules} replaces LLM calls with hand-written branching rules crafted per hardware type. Every controller runs from \textbf{two distinct random $8$-point initial sets (Trial 1 and Trial 2, $12$ builds total)}.

\begin{figure*}[t]
    \centering
    \includegraphics[width=0.98\textwidth]{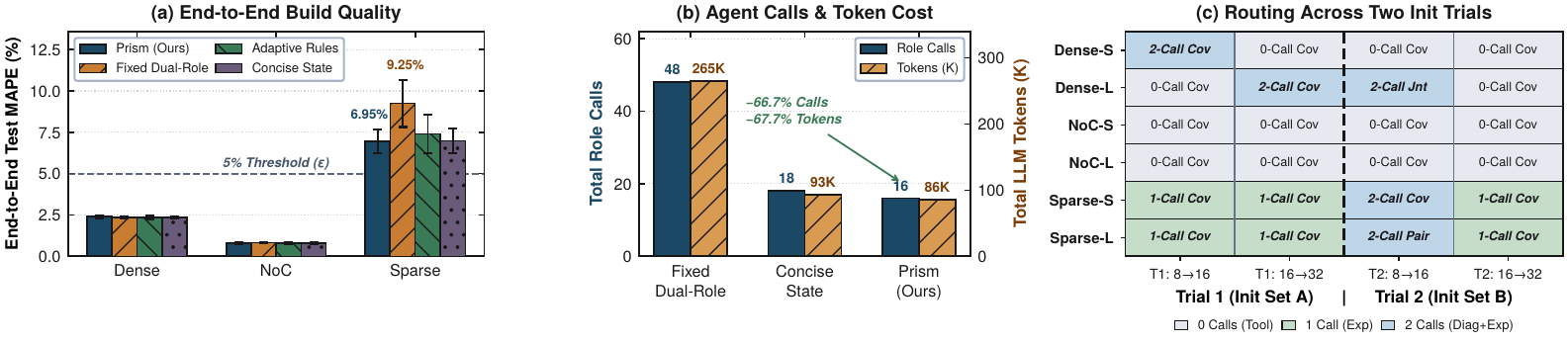}
    \caption{Comparison across $12$ independent builds from two initial sample sets (Trial 1 and Trial 2 $\times$ $6$ tasks): (a) test MAPE with two-trial range bars, (b) total LLM calls and token usage, and (c) per-step LLM call counts (\id{0-Call}, \id{1-Call}, \id{2-Call}) and chosen sampling strategies across both trials.}
    \label{fig:collaboration}
\end{figure*}

\subsection{Accuracy, Speed, and Feature-Model Matching (RQ1 \& RQ2)}
\label{subsec:main_results}

\textbf{Overall Performance (RQ1).} Table~\ref{tab:main_results} and Fig.~\ref{fig:end_to_end} present results on all $144$ unseen test points. Prism achieves $\mathbf{2.08\%}$, $\mathbf{0.86\%}$, and $\mathbf{7.14\%}$ mean MAPE with $\mathbf{6{,}683\times}$, $\mathbf{661\times}$, and $\mathbf{220\times}$ median query speedups across Dense, NoC, and Sparse modules, placing all three in the low-error, high-speed corner of Fig.~\ref{fig:end_to_end}(c). Averaged across all six tasks, Prism ($3.36\%$ MAPE) reduces overall error by $\mathbf{51.2\%}$ over Direct Black-Box ($6.88\%$), by $\mathbf{45.1\%}$ over Predefined Hybrid ($6.12\%$), and by $\mathbf{58.9\%}$ over ESM ($8.18\%$).

\textbf{Why Different Hardware Modules Match Different Paths (RQ2).} The rightmost column of Table~\ref{tab:main_results} shows how Prism adapts its feature edge and predictor node to each bottleneck. On \textbf{Dense systolic arrays}, $3.25\times$ read-bandwidth extrapolation reduces true transfer cycles roughly inversely with bandwidth. Without an analytical formula, every pure ML method (Direct Black-Box, ESM, and DOSA Direct) flattens out outside the training range and drifts to $11.59\%\text{--}12.64\%$ mean MAPE ($21.27\%$ on \id{Dense-L}). Retaining the first-order read formula lets Prism cut Dense mean error by $\mathbf{83.6\%}$ to $\mathbf{2.08\%}$. Prism also adapts complexity across the two arrays: on \id{Dense-S}, output SRAM is large enough to avoid writeback stalls, so the read formula alone reaches $1.35\%$ MAPE, meets $\boldsymbol{\epsilon}$, and selects the white-box node ($5.55\times$ faster than black-box ensembles). On \id{Dense-L}, small output SRAM triggers writeback stalls where points with identical merged read time take $4{,}178$ versus $5{,}589$ cycles ($\mathrm{Err}_{\min} = 14.45\%$). Prism rules out coarse \id{scalar} and pairs per-port \id{ports} features with hybrid ExtraTrees ($2.80\%$ MAPE), achieving lower error and $6.56\times$ higher median speedup than DOSA Residual, which runs a $7$-layer MLP on both arrays ($\mathbf{6{,}683\times}$ vs.\ $1{,}019\times$).

On \textbf{on-chip interconnects} (\id{NoC-S}, \id{NoC-L}), latency rises steeply near link saturation. Prism selects the \id{route} link-load edge with hybrid Ridge regression, reaching $\mathbf{0.86\%}$ MAPE and $\mathbf{661\times}$ speedup, whereas ESM stops early at $16$ samples on part of its runs ($21.3$ average samples), under-sampling high-injection congestion and leaving $1.73\%$ MAPE.

On \textbf{sparse accelerators} (\id{Sparse-S}, \id{Sparse-L}), identical matrix shapes, total nonzeros, multipliers, and tilings still jump from $2{,}568$ to $4{,}268$ cycles across row-skew patterns ($\mathrm{Err}_{\min} = 24.87\%$). Because the idealized formula assumes balanced work across multipliers, enforcing it in Predefined Hybrid degrades error to $14.91\%$ MAPE ($36.77\%$ P90). Under five varying knobs and $B = 32$, CV error stays above $5\%$, and Prism eliminates coarse \id{total} while dropping the mismatched formula in favor of row-distribution edge \id{dist} with black-box Ridge, reaching the lowest error at $\mathbf{7.14\%}$ ($\mathbf{-52.1\%}$ vs.\ Predefined Hybrid, $\mathbf{-32.8\%}$ vs.\ ESM).

\subsection{LLM Call Savings Across Initial Sample Sets (RQ3)}
\label{subsec:collab_eval}

\begin{table}[t!]
\centering
\caption{LLM Call Cost, Token Usage, and Test MAPE across $12$ Independent Builds ($6$ Tasks $\times$ $2$ Initial Sample Trials)}
\label{tab:orchestration}
\scriptsize
\renewcommand{\arraystretch}{1.04}
\setlength{\tabcolsep}{2.8pt}
\begin{tabular}{@{}lcccccc@{}}
\toprule
\textbf{Controller} & \textbf{LLM Calls} & \textbf{Tokens} & \textbf{Reach $\boldsymbol{\epsilon}$} & \textbf{Dense} & \textbf{NoC} & \textbf{Sparse} \\
\midrule
Fixed Dual-Role & $48$ & $265.0\text{K}$ & $7/12$ & $2.36\%$ & $0.82\%$ & $9.25\%$ \\
Single-Agent$^\dagger$ & $24$ & $136.8\text{K}$ & $4/6$ & $2.08\%$ & $0.88\%$ & $7.14\%$ \\
Concise State & $18$ & $93.3\text{K}$ & $7/12$ & $2.36\%$ & $0.79\%$ & $6.98\%$ \\
Adaptive Rules & $0$ & $0$ & $8/12$ & $2.35\%$ & $0.79\%$ & $7.41\%$ \\
\textbf{Prism (Ours)} & $\mathbf{16}$ & $\mathbf{85.7\text{K}}$ & $\mathbf{8/12}$ & $\mathbf{2.39\%}$ & $\mathbf{0.79\%}$ & $\mathbf{6.95\%}$ \\
\bottomrule
\multicolumn{7}{@{}l@{}}{\scriptsize $^\dagger$On $6$ Trial-1 builds ($3\times$ Prism's $8$ LLM calls / $46.1\text{K}$ tokens).}
\end{tabular}
\end{table}

Table~\ref{tab:orchestration} and Fig.~\ref{fig:collaboration} summarize the $12$ builds across Trial 1 and Trial 2. Fixed Dual-Role triggers $48$ LLM calls ($265.0\text{K}$ tokens) with $9.25\%$ Sparse MAPE. By switching to $0$ LLM calls once $\boldsymbol{\epsilon}$ is met ($8/8$ Dense and NoC builds reach $\boldsymbol{\epsilon}$) and skipping redundant diagnosis once Eq.~\eqref{eq:collision_floor} eliminates a clashing edge, Prism uses only $\mathbf{16}$ LLM calls and $\mathbf{85.7\text{K}}$ tokens ($\mathbf{-66.7\%}$ calls, $\mathbf{-67.7\%}$ tokens, zero invalid fallbacks) while lowering Sparse MAPE to $\mathbf{6.95\%}$ ($5.19\%$ and $5.85\%$ on \id{Sparse-S}). Against Single-Agent ($24$ calls on $6$ Trial-1 builds), Prism cuts LLM calls by $3\times$ at equal accuracy.

Fig.~\ref{fig:collaboration}(c) shows how Prism adapts to each random initial draw rather than following a fixed script. \id{NoC-S} and \id{NoC-L} meet $\boldsymbol{\epsilon}$ at $8$ points and run $0$-call coverage (\id{0-Call Cov}) across both subsequent steps. On \id{Dense-L}, Trial 1 initially draws larger buffers without stalls (\id{0-Call Cov}) and calls both agents (\id{2-Call Cov}) only after $16$ points expose small-buffer contention. In Trial 2, the initial $8$ points immediately show stall errors: $\text{Agent}_{\mathrm{Diag}}$ suggests edge \id{ports} and $\text{Agent}_{\mathrm{Exp}}$ selects \id{Joint} (\id{2-Call Jnt}) to pair high read bandwidth with small output SRAM, enabling hybrid trees to meet $\boldsymbol{\epsilon}$ at $16$ points and return to \id{0-Call Cov}. On \id{Sparse-S} and \id{Sparse-L}, Trial 1 catches equal-nonzero clashes at $8$ points and runs \id{1-Call Cov} throughout, whereas Trial 2 runs \id{2-Call Cov} and \id{2-Call Pair} in step 1 before dropping to \id{1-Call Cov} once the coarse edge is ruled out at $16$ points.

\subsection{Ablation Studies}
\label{subsec:ablation}

Three ablations clarify Prism's internal design. First, removing the explicit confirmed-versus-hypothesis tags in Concise State misses \id{Joint} on \id{Dense-L} Trial 2, raising calls to $18$ ($93.3\text{K}$ tokens) and lowering $\boldsymbol{\epsilon}$-attainment from $8/12$ to $7/12$. Second, hand-written Adaptive Rules reach $7.41\%$ Sparse MAPE (vs.\ Prism's $6.95\%$) without LLM calls, yet require crafting new rules whenever a new hardware module is added, whereas Prism reasons directly from text feature descriptions in $\mathcal{A}$. Third, disabling Eq.~\eqref{eq:collision_floor} only at final $B = 32$ selection leaves chosen paths unchanged because $3$-fold CV at $32$ samples already penalizes overly coarse edges, showing that pre-fit clash filtering acts mainly in the early $8$- and $16$-sample rounds to eliminate bad edges early and save diagnosis LLM calls.

\section{Related Work}
\label{sec:related}

\textbf{Cycle-Accurate Simulators and White-Box Models.} Simulators for systolic arrays~\cite{scalesim_ispass20,scalesim3}, interconnects~\cite{booksim}, and sparse accelerators~\cite{stonne} provide timing references at high runtime cost. Analytical models including Timeloop~\cite{timeloop}, MAESTRO~\cite{maestro}, Accelergy~\cite{accelergy}, TENET~\cite{tenet}, Sparseloop~\cite{sparseloop}, and Chiplet Actuary~\cite{chiplet_actuary} accelerate DSE via closed-form relations~\cite{gamma,cosa}, yet lose accuracy under queuing, port stalls, or load skew. Prism uses these fast first-order formulas as analytical starting points and combines or switches to learned models when needed.

\textbf{Black-Box Surrogates and Hybrid Cost Modeling.} Learned predictors estimate latency for TPUs~\cite{kaufman_tpu}, edge NPUs~\cite{perfsage}, GPUs~\cite{neusight}, and CPUs~\cite{boom_explorer} alongside Bayesian search~\cite{sakhuja_hpca23,gao_bo_iccad24}. Active learning methods such as ESM~\cite{esm} apply Query by Committee~\cite{qbc} and experimental design~\cite{tdesign} to pure black-box models that drift outside sampled scales. Hybrid models including DOSA~\cite{dosa}, Concorde~\cite{concorde}, and LLMulator~\cite{llmulator} pair priors with learning yet fix one manual feature and regressor combination per architecture, whereas Prism automates feature filtering and model selection in a feature-model graph.

\textbf{LLM Agents in Hardware Design.} Recent studies apply LLM agents to RTL and processor design~\cite{gpt4aigchip,chatcpu}, architecture search~\cite{agenticdse,lemoe}, and equation discovery~\cite{llmsr}. Whereas AgenticDSE~\cite{agenticdse} invokes multi-agent reasoning inside outer-loop DSE search, Prism wakes agents on demand offline to construct a standalone numerical cost model ($0$ LLM calls at DSE).

\section{Conclusion}
\label{sec:conclusion}

We presented \textbf{Prism}, an agent-collaborative framework that automates hybrid cost model design across diverse AI accelerator modules. By connecting analytical formulas, multi-level feature sets, and white-box, hybrid, and black-box predictors in a feature-model graph, ruling out clashing feature edges before fitting, prioritizing faster models once target accuracy is met, and calling LLM agents only on unresolved errors, Prism achieves $0.86\%$ to $7.14\%$ mean MAPE and $220\times$ to $6{,}683\times$ speedups across six tasks while cutting LLM calls by $66.7\%$ and token usage by $67.7\%$.

\section*{Content Generated by AI}
Gemini assisted with prose polishing and plotting scripts, and offline agent experiments invoked the \id{deepseek-flash} model service. The authors take full responsibility for all text, code, and experimental data.

\clearpage
\bibliographystyle{IEEEtran}
\bibliography{references}

\end{document}